\documentclass[twocolumn]{aastex631}
\usepackage{enumitem}
\usepackage{comment}
\usepackage{graphicx}
\graphicspath{{./figures/}{./}}
\usepackage{hyperref}
\usepackage{booktabs}

\usepackage{soul} 
\usepackage{amsmath}
\usepackage{amssymb}
\usepackage{xspace}
\usepackage{xifthen}

\newcommand{\ie}{i.e.\xspace}
\newcommand{\eg}{e.g.\xspace}

\newcommand{\vs}{vs.\xspace}

\mathchardef\mhyphen="2D

\newlength{\dhatheight}

\newcommand{\unit}[1]{\ensuremath{\mathrm{\,#1}}\xspace}

\newcommand{\Gyr}{\unit{Gyr}}

\newcommand{\degree}{\ensuremath{{}^{\circ}}\xspace}
\newcommand{\mas}{\unit{mas}}

\newcommand{\asec}{\unit{arcsec}}

\newcommand{\km}{\unit{km}}
\newcommand{\kms}{\km \second^{-1}}
\newcommand{\pc}{\unit{pc}}
\newcommand{\kpc}{\unit{kpc}}

\newcommand{\second}{\unit{s}}

\newcommand{\Msun}{\unit{M_\odot}}

\newcommand{\magn}{\unit{mag}}

\newcommand{\e}{\unit{e^{-}}}

\newcommand{\masyr}{\mas \unit{yr}^{-1}}

\newcommand{\secref}[1]{Section~\ref{sec:#1}}

\newcommand{\figref}[1]{Fig.~\ref{fig:#1}}

\newcommand{\bandvar}[2][]{%
  \ifthenelse{\isempty{#1}}{\var{#2}}{\var{#2\_#1}}%
}

\newcommand{\Gaia}{\textit{Gaia}\xspace}

\newcommand{\var}[1]{\ensuremath{\texttt{\MakeUppercase{#1}}}\xspace}

\newcommand{\given}{\ensuremath{ \,|\, }\xspace}

\newcommand{\pdf}{PDF\xspace}

\providecommand\physrep{\ref@jnl{Phys.~Rep.}}%
\providecommand\apjs{\ref@jnl{ApJS}}%
\providecommand{\jcap}{\ref@jnl{JCAP}}%

\newcommand{\true}[1]{\tilde{#1}}
\newcommand{\bs}[1]{\boldsymbol{#1}}

\usepackage[absolute,overlay]{textpos}

\begin{document}

\shortauthors{Tavangar et al.}

\title{A spur enters the fray: a new off-track feature in ATLAS--Aliqa Uma from \Gaia DR4 and DES}


\author[0000-0001-6584-6144]{Kiyan Tavangar}
\affiliation{Department of Astronomy, Columbia University, New York, NY 10027, USA}

\author[0000-0003-0872-7098]{Adrian~M.~Price-Whelan}
\affiliation{Center for Computational Astrophysics, Flatiron Institute, Simons Foundation, 162 Fifth Avenue, New York, NY 10010, USA}

\author[0000-0002-0572-8012]{Vedant Chandra}
\altaffiliation{NASA Hubble Fellow}
\affiliation{Department of Physics and Kavli Institute for Astrophysics and Space Research, Massachusetts Institute of Technology, Cambridge, MA 02139, USA}

\author[0000-0003-3954-3291]{Nathaniel Starkman}
\affiliation{Department of Physics and Kavli Institute for Astrophysics and Space Research, Massachusetts Institute of Technology, Cambridge, MA 02139, USA}

\author[0000-0001-8042-5794]{Jacob Nibauer}
\affiliation{Center for Astrophysics $\mid$ Harvard \& Smithsonian, 60 Garden St, Cambridge, MA 02138, USA}
\affiliation{The NSF AI Institute for Artificial Intelligence and Fundamental Interactions, Cambridge, MA 02139, USA}

\author[0000-0001-6244-6727]{Kathryn V. Johnston}
\affiliation{Department of Astronomy, Columbia University, New York, NY 10027, USA}


\correspondingauthor{Kiyan Tavangar}
\email{k.tavangar@columbia.edu}

\begin{abstract}
Stellar streams from disrupted globular clusters are sensitive to perturbations from otherwise invisible dark matter subhalos.
These encounters should leave behind morphological disturbances like under-densities, discontinuities, and off-track features.
Precise data from surveys like \Gaia have revealed complex structures in previously known streams like the ATLAS--Aliqa Uma (AAU) stream, which has a ``kink'' and clear density and width variations along the stream.
We use astrometry from \Gaia Data Release 4 (DR4) and photometry from the Dark Energy Survey to characterize the density and kinematics of AAU using \texttt{thalweg}, a new, flexible stream density modeling framework.
We report the discovery of a new off-track ``spur'' feature in AAU spanning $\simeq 2.5\degree$ ($\simeq 1\kpc$), which represents a $6.2\sigma$ excess over our model of the stream and background alone.
Like its counterpart in the GD-1 stream, the AAU spur is asymmetrically located on one side of the stream and is potentially connected to a nearby underdensity along the stream track.
Furthermore, while it is well-separated from the stream on the sky, it is broadly comoving with the stream with a slight proper motion offset of $7.8\pm 3.8 \kms$ along the stream.
The existence of under-densities and spurs in two well-studied streams suggests that such features may be common.
Detailed stream modeling will help distinguish perturbations by dark matter subhalos from those by baryonic structures, and thus will enable novel constraints on the nature of dark matter.

\end{abstract}


\section{Introduction} \label{sec:intro}

Stellar streams form as tidal forces strip stars from globular clusters and dwarf galaxies as they orbit within the Milky Way.
In a smooth, static gravitational field, globular cluster streams formed from steady
tidal disruption are dynamically cold and relatively smooth, with minor density
variations from epicyclic overdensities \citep[e.g.,][]{Kupper:2012}.
However, other structures may perturb streams, such as giant molecular
clouds, other globular clusters, the Galactic bar and spiral arms, or massive satellites such as the Large Magellanic Cloud \citep[\eg][]{Amorisco:2016, Ferrone:2025, Price-Whelan:2016, Pearson:2017, Zhou:2026, Koposov:2019, Erkal:2019, Shipp:2021, Guillaume:2026, Arora:2026}.
Dynamically cold streams are also likely sensitive to low-mass dark matter subhalos \citep{Johnston:02, Ibata:02, Carlberg:09, Yoon:2011, Erkal:2016}, providing a unique way to study the low-mass end of the dark matter halo mass function.
Subhalos with infall masses prior to tidal stripping $M_\mathrm{peak} \lesssim 10^8\,M_\odot$ are not expected to host detectable dwarf galaxies, and their abundance and internal structure differ between dark matter models \citep[\eg][]{Blumenthal:1984, Spergel_Steinhardt:2000, Hu:2000, Nadler:2026}.
Searching for signatures of perturbation in streams is therefore a promising avenue for constraining the nature of dark matter.

Many of the $\gtrsim 150$ discovered Milky Way streams 
show complex morphologies, including density variations,
under-densities, bifurcations, and off-track features.
Stream member stars found away from the stream track are especially informative because such features are hard to produce without a close encounter with a compact perturber.
The clearest example is the spur in the GD-1 stream \citep{Price-Whelan_Bonaca:2018, deBoer:2020}:
this feature could plausibly have formed from a close subhalo flyby \citep{Bonaca:2019}, but its origin is still debated \citep{Dillamore:2022, Segovia:2026}.
Finding more off-track features in other streams is therefore important for understanding the formation of these features and their implications for constraining dark matter.

Most stream density models (used to find features or member stars in a stream) fit a
single track for the stream whose position, width, and density vary smoothly as a
one-dimensional function of position along the stream \citep[\eg][]{Erkal:2017,
deBoer:2018, Koposov:2019, Li:2021, Patrick:2022, Tavangar:2022, Ferguson:2022}.
With these models, off-track stars are absorbed into the width or the background model.
Other models, like \citet{Starkman:2025}, allow for explicit inclusion of known off-track features.
In past work, we developed a flexible stream modeling framework that automatically includes
an off-track component \citep[][hereafter TPW25]{Tavangar:2025}, which recovers the GD-1
spur and ``blob'' in an automated way (both were originally found from visual inspection
in \citealt{Price-Whelan_Bonaca:2018}).

Here, we combine \Gaia Data Release 4 \citep[DR4;][]{Gaia:2016, Gaia_dr4:2026}
astrometry with photometry from the Dark Energy Survey \citep[DES;][]{DES:2005, DES:2021} to search
for off-track features in the ATLAS--Aliqa Uma (AAU) stream.
ATLAS and Aliqa Uma were originally discovered as two separate streams in the VST ATLAS survey \citep{Shanks:2013} and DES, respectively \citep{Koposov:2014, Shipp:2018} before subsequent data and analyses found that they likely originated from the same progenitor \citep[][hereafter L21]{Li:2021}.
Given its length and orbit, AAU is expected to have experienced multiple significant subhalo
encounters, making it one of the most promising streams for detecting dark matter
substructure \citep{Chandra:2026, Lu:26}.
Indeed, it already shows a ``kink'' (where the two stream segments overlap), a
``broadening'' of the ATLAS segment (an increase in the stream width), and density
variations along its length \citep{Li:2021, Patrick:2022}.

In this work, we use an updated version of the TPW25 framework, incorporating the \citet{Starkman:2025} framework for the photometric component, to model the density, kinematics, and photometry of AAU, and we report the discovery of a new off-track spur feature in the stream.
This spur is separated from the main stream track and has a slight proper motion offset that is only detectable with the improved proper motion precision of \Gaia DR4.

\section{Data} \label{sec:data}

We analyze AAU using photometric, astrometric, and spectroscopic data.
For consistency with prior work and easier visualization, we convert star on-sky and proper motion data to the AAU stream frame of L21, as implemented in galstreams \citep{Mateu:2023}, oriented so $\phi_1$ increases from Aliqa Uma to ATLAS. 
Proper motions in these coordinates are denoted with $\mu_{\phi_1}$ and $\mu_{\phi_2}$, where the former implicitly contains a multiplicative $\cos \phi_2$ factor.

Our on-sky selection is $-23 \degree < \phi_1 < 11\degree$ and $-4\degree < \phi_2 < 3.5\degree$.
We mask a $1.5 \degree$ radius region around the Fornax dwarf galaxy and a $0.4 \degree$ region around NGC 288 to avoid contamination from these objects.

The photometric data is from DES Data Release 2 \citep{DES:2005, DES:2021}.
We make a star--galaxy separation with \texttt{extended\_class\_coadd} $\leq 1$, impose a faint magnitude cut at \texttt{mag\_auto\_g}$<24.2 \magn$, and cut stars with \texttt{flags\_g} $\geq 4$ or \texttt{flags\_r} $\geq 4$.
We use PSF magnitudes (\texttt{wavg\_mag\_psf}), falling back to \texttt{mag\_auto} where these are unavailable, and apply a reddening correction using the extinction coefficients given in \citet{DES:2021}; we denote the corrected magnitudes as $g_0$ and $r_0$.
To quantify the completeness of this catalog, we model the distribution of $g_0$ for all stars with $g_0 > 22 \magn$ in each $2\degree \times 1\degree$ bin in $(\phi_1, \phi_2)$ as an exponential in $g_0$ multiplied by a logistic selection function $S(g_0; \phi_1, \phi_2)$, and fit for the slope, the 50\% completeness magnitude, and the width of the logistic.
In all bins the catalog is $\geq 99\%$ complete for $g_0 < 23.5 \magn$, the faint limit of our sample (see below).
Finally, we make a cut in the color--magnitude space around an isochrone for AAU.
First, to account for the distance variation along the stream, we shift all stars into absolute magnitude--color space using the distance track from L21.
We use a Dotter isochrone in \texttt{ugali}\footnote{https://github.com/DarkEnergySurvey/ugali} \citep{Bechtol:2015} with parameters [Fe/H] $=-2.24$ and age $= 12$ \Gyr.\footnote{While L21 report [Fe/H]$=-2.2$ and age$=12.5 \Gyr$, the Dotter isochrones are provided on a fixed grid, and these two values were the closest match to the literature. Since we then allow the isochrone to shift to match the data, we do not expect this to influence the results.}
Because this theoretical isochrone is not a perfect match to the data, we allow a translation in both color and absolute magnitude (but keep the shape fixed), finding the shift that best fits the data.
The fit is done on a selection of stars with $\vert \phi_2 - \phi_2^{\rm L21}(\phi_1) \vert  < 0.5 \degree$, $\vert \mu_{\phi_1} - \mu_{\phi_1}^{\rm L21}(\phi_1) \vert < 1 \masyr$, $\vert \mu_{\phi_2} - \mu_{\phi_2}^{\rm L21}(\phi_1) \vert < 1 \masyr$ and $19 \magn < g_0 < 21 \magn$, where all stars are converted to their absolute magnitudes using the L21 distance track.
We recover a best-fitting shift of $0.05 \magn$ in $g-r$ and $0.18 \magn$ in $M_g$.
We then choose all stars with $g_0 <23.5$ 
and $\vert (g_0 - r_0) - \mathrm{iso}_{g-r} \vert < (0.075^2 + (2\sigma_{g-r})^2)^{0.5}$, where $\sigma_{g-r} = \sqrt{(\sigma_g^2 + \sigma_r^2)}$.
Because we introduce this faint magnitude limit, we modify $S$ defined above so that it drops to $0$ for $g_0 > 23.5$.
We also select stars in the same horizontal branch polygon as in TPW25.

We then find all DES stars in \Gaia DR4 by locating the nearest \Gaia source within a $1 \asec$ radius of each DES source. 
If multiple DES sources are closest to the same \Gaia source, only the closest DES object is matched to it.
Matched objects get their \Gaia measurements added to the dataset.
For these stars, we make a few astrometric selections in \Gaia DR4 to remove background stars:
\begin{itemize}[leftmargin=0.5cm, itemsep=-1mm]
\vspace{-6pt}
    \item a parallax cut of $\varpi - 2\,\sigma_\varpi < 0.25~\mathrm{mas}$ to eliminate nearby sources
    \item two proper motion cuts: $-2.52 \masyr < \mu_{\phi_1} < 1.92 \masyr$; $-3.13 \masyr < \mu_{\phi_2} < 1.61 \masyr$
\end{itemize}
The proper motion selection represents a box with a $2 \masyr$ buffer around the minimum and maximum values of $\mu_{\phi_1}^{\rm L21}(\phi_1)$ and $\mu_{\phi_2}^{\rm L21}(\phi_1)$.
We use the \Gaia DR4 celestial reference frame (CRF4) quasar sample (Gaia Collaboration, Klioner et al., in prep.) to cut likely quasars.
Any star in our sample within $1\asec$ of a CRF4 source (\texttt{in\_crf4} in the \texttt{gaia\_crf4} table) is excluded.
This quasar cut is helpful because the stream's proper motion selection region includes $(0,0)$, where contaminating quasars are clustered.

Finally, we use radial velocity data from the \Gaia DR4 Radial Velocity Spectrograph \citep[RVS;][]{Sartoretti:2026} and the Southern Stellar Stream Spectroscopic Survey \citep[S$^5$;][]{S5}.
For stars with radial velocity measurements, we select $\vert v_r - v_r^{\rm L21}(\phi_1) \vert < 200 \kms$.

This full data sample consists of 74,592 stars, 8,665 of which have proper motions, with 363 of those having radial velocities.

From this dataset we create stream and background subsets.
The stream subsample selects stars with:
\begin{itemize}[leftmargin=0.5cm, itemsep=0mm]
\vspace{-6pt}
    \item $\vert \phi_2 - \phi_{2}^{\rm L21}(\phi_1) \vert < 0.5 \degree$
    \item $\vert \mu_{\phi_1} - \mu_{\phi_1}^{\rm L21}(\phi_1) \vert < (0.5^2 + (2\sigma_{\mu_{\phi_1}})^2)^{0.5} \masyr$
    \item $\vert \mu_{\phi_2} - \mu_{\phi_2}^{\rm L21}(\phi_1) \vert < (0.5^2 + (2\sigma_{\mu_{\phi_2}})^2)^{0.5} \masyr$
\end{itemize}
The background subsample includes all stars with $\vert \phi_2 - \phi_{2}^{\rm L21}(\phi_1) \vert \geq 0.5 \degree$.
In all, the stream subsample has 766 stars and the background subsample has 62,277 stars.

\section{Methods} \label{sec:methods}

We model AAU with \texttt{thalweg}, an updated version of the TPW25 framework.
A full description of \texttt{thalweg} will appear in a future publication (Tavangar et al. in prep.).
The \texttt{thalweg} framework code\footnote{\url{https://github.com/ktavangar/thalweg/}} and the AAU model\footnote{\url{https://github.com/ktavangar/stream-models/tree/aau-spur-paper}} are publicly available.



\subsection{The TPW25 Framework} \label{sec:recap}

Our updated framework --- \texttt{thalweg} --- keeps the same general structure of the method defined in TPW25.
In both, we model the stellar distribution in a set of coordinates (at minimum, two sky positions, but typically astrometry as well) as a mixture of background, stream, and (stream) off-track components.
Its primary improvement over prior stream density modeling methods is that we explicitly include an off-track component to capture and characterize stream members lying away from the main stream track.
This is a probabilistic model of the data, and therefore includes a likelihood function and accounts for data uncertainties and (new) incompleteness.
The \pdf for a star's true coordinates $\true{\bs{y}}$ is 
\begin{equation} \label{eqn:total_prob_dens}
    p(\true{\bs{y}} \given \bs{\theta}) =
        \alpha_s \, p_s(\true{\bs{y}} \given \bs{\theta}_s) +
        \alpha_b \, p_b(\true{\bs{y}} \given \bs{\theta}_b) +
        \alpha_o \, p_o(\true{\bs{y}} \given \bs{\theta}_o)
\end{equation}
where $\bs{\theta} = (\bs{\theta}_s, \bs{\theta}_b, \bs{\theta}_o)$ and $\bs{\alpha} = (\alpha_s,\alpha_b, \alpha_o)$ are the mixing coefficients that specify the relative contributions of the stream, background, and off-track components to the overall density distribution (and $\alpha_s + \alpha_b + \alpha_o= 1$).
The likelihood of the observed data $\bs{y}$ is then
\begin{equation}
    p(\bs{y} \given \bs{\theta}) =
        \int \mathrm{d}\true{\bs{y}} \,
            p(\bs{y} \given \true{\bs{y}}) \,
            p(\true{\bs{y}} \given \bs{\theta})
\end{equation}
where we assume Gaussian observational noise on the kinematic coordinates using the per-coordinate uncertainties from \Gaia DR4, which enables analytic marginalization over the true $\true{\bs{y}}$ per star.
For the photometric coordinates, the background is modeled directly in observed magnitudes and the stream isochrone model has a free intrinsic color width that absorbs photometric errors. 
We refer the reader to TPW25 for details of each component.

\begin{figure*}[th!]
    \centering
    \includegraphics[width=\textwidth]{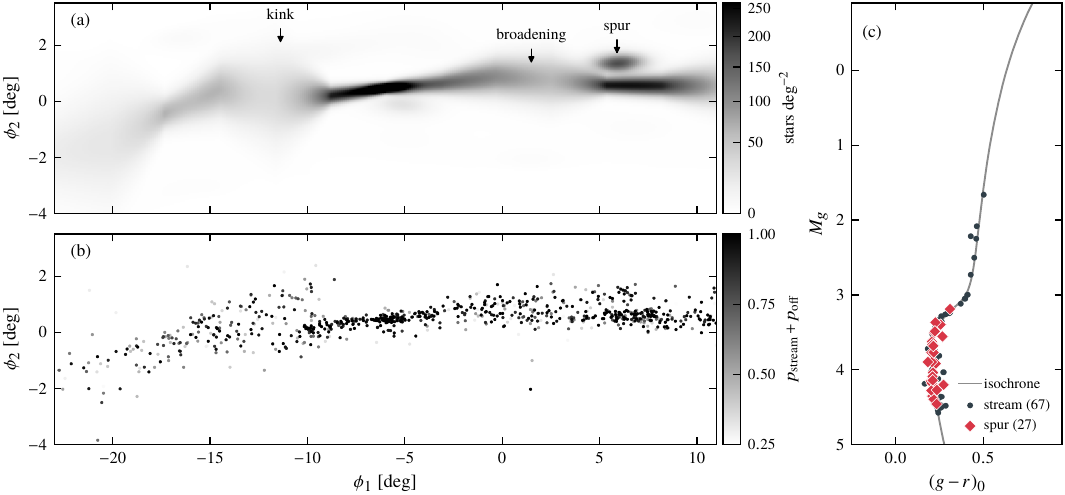}
    \caption{A comparison of our inferred stream plus off-track density model (top; evaluated at the median of the variational posterior) with a visualization of high membership-probability stars in the \Gaia DR4 data (bottom).
    The sky region is truncated at the right edge ($\phi_1 = 11\degree$) due to the DES footprint.
    \textit{Right}: High probability AAU members in the \Gaia DR4 data in the spur region $4.5\degree<\phi_1<7\degree$. 
    The black points ($N=53$) are stars on the main stream track ($\vert \phi_2 \vert < 0.7\degree$) and the red diamonds ($N=22$) are spur members ($\phi_2 > 0.7\degree$).
    The black solid line shows the theoretical Dotter isochrone (age$=12 \Gyr$, [Fe/H]$=-2.24$ dex, shifted by $(0.05, 0.18) \magn$) used to make the initial sample selection.}
    \label{fig:aau_on_sky}
\end{figure*}

\subsection{Model setup for AAU} \label{sec:model_setup}

\texttt{thalweg} adds two main features to the TPW25 framework.
First, the data $\bs{y}$ can now include photometry.
As in \citet{Starkman:2025}, we model the stream and background in color and apparent magnitude using a mixture of an isochrone (a ``simple stellar population'') and a flexible normalizing flow model of the background.
We account for the selection function for the stream component (the background photometric component is already fit to the incomplete data) using the $S(g_0,\phi_1,\phi_2)$ derived in \secref{data}, although in practice our sample is $>99\%$ complete at its faint limit $g_0<23.5 \magn$, meaning the effect of $S$ is negligible.
Second, the parameters of off-track nodes (\eg amplitudes), which had independent priors in TPW25, can now be correlated through a Gaussian process (GP) over the node positions, so an extended feature no longer has to be recovered independently at each node.

For the stream component, we model the density along $\phi_1$ as a mixture of normals with fixed means spaced every $2.83\degree$.
As in TPW25, the $\phi_2$, $\mu_{\phi_1}$, $\mu_{\phi_2}$, and $v_r$ distributions are truncated normals with parameters that vary along $\phi_1$ as cubic splines, with nodes every $\Delta \phi_1 = 2.83\degree$ for $\phi_2$ and every $\Delta \phi_1 = 5.67\degree$ for the kinematics. 
This node spacing is arbitrary but we verified that both narrower and wider node spacings do not significantly alter results.
We model the stream's photometry with a density distribution along the Dotter isochrone from \secref{data}: Gaussian in color across the isochrone, with a luminosity function set by a Kroupa initial mass function.
Because the isochrone does not match the data exactly, we fit a distance-modulus offset, a color offset, and an intrinsic color width.
We multiply this term by the selection function $S(g_0, \phi_1, \phi_2)$ and renormalize over the selected magnitude range, so that the model only predicts stars the survey could have observed.

For the background component, we model the density along $\phi_1$ in the same way, with five nodes spaced every $\Delta \phi_1 = 8.5\degree$.
The $\phi_2$ distribution is a linear gradient whose slope varies along $\phi_1$ as a linear spline with the same node spacing in $\phi_1$.
As in TPW25, each kinematic coordinate ($\mu_{\phi_1}, \mu_{\phi_2}$ and $v_r$) follows a mixture of two truncated normals whose parameters vary along $\phi_1$ as cubic splines.
We model the background photometry with a conditional normalizing flow, $p_b(g_0, r_0 \vert \phi_1)$. 
We use a masked autoregressive flow with rational-quadratic spline transforms, fit by maximum likelihood to the background subsample (\secref{data}) and later held fixed in the full fit.
We chose this architecture by training twelve configurations ($4$--$16$ layers, widths $32$--$64$, depths $1$--$2$, each with 8 spline knots) and comparing their mean log-likelihoods on a held-out $15\%$ of the background subsample; the best architecture for AAU has 4 layers, width 50, depth 2, and 8 nodes.

The off-track component differs the most from our implementation in TPW25.
In TPW25, we placed nodes on a rectangular grid and fit the amplitude and widths of a 2D normal at each node.
We now instead use a diamond lattice, with nodes $1.25\degree$ apart in $\phi_1$ within a row and $0.33\degree$ apart in $\phi_2$ within a column, which better recovers features oriented diagonally to the stream.
We fix each node's widths to half the lattice spacing in each direction and only leave the amplitudes as free parameters.
This allows us to place many more nodes at the same computational cost, which resolves smaller features.
This also removes the degeneracy between node widths and amplitudes, which we previously handled with strict priors on the widths.
We use a GP prior with a squared-exponential kernel on the node amplitudes and kinematics, with length scales $(l_{\phi_1}, l_{\phi_2}) = (1.25\degree, 0.33\degree)$, equal to the node spacing.
This encourages smoothness in the off-track features.
As in TPW25, any off-track features are required to have proper motions within ${\rm min}(5\sigma,0.25 \masyr)$ and radial velocities within ${\rm min}(5\sigma,10 \kms)$ of the stream's kinematics at the same $\phi_1$ location, where $\sigma$ is the recovered velocity dispersion of the stream from the model at that $\phi_1$.

\subsection{Fitting the model} \label{sec:vi}

As in TPW25, we use variational inference \citep[VI;][]{Jordan:99, Wainwright:08, Blei:17} to approximate the posterior distribution of the model parameters.
VI is a computationally efficient method that replaces the posterior with a simpler ``guide'' distribution whose parameters are optimized to maximize the evidence lower bound (ELBO).
We use the \texttt{AutoLowRankMultivariateNormal} guide in \texttt{numpyro}, which allows for correlations between parameters. 

Before running the full model, we initialize the background and the stream component separately by fitting each to its data subsample (\secref{data}), as in TPW25.
In TPW25, we fit the stream component alone, which implicitly assumed the stream subsample was pure, so any background contamination biased the initial kinematic distributions of the stream component.
Here we add a simple contamination component to the stream initialization.
The only free parameter for this is the density along $\phi_1$, initialized to the background density.
The $\phi_2$ and kinematic distributions are uniform, and the photometry is the background flow renormalized by the selection function.
We emphasize that this simplified contamination component is only used for the stream component parameter \emph{initialization} and is not part of the full model.

For the full model fit, we fix the background parameters from its initialization and optimize the stream and off-track parameters for 10,000 steps with the Adam optimizer \citep{Kingma:2014}.
We use an adaptive learning rate that goes from $5\times10^{-3}$ to $5\times10^{-5}$ over 10,000 steps to ensure we search a large area of the parameter space at first, and then thoroughly explore the region near the best solution.
We clip the gradients element-wise at $\pm 10$ before each Adam update.

\section{Results} \label{sec:results}

While we model the full AAU stream contained in the DES footprint, here we focus on the newly discovered spur and leave a detailed analysis of other parts of the stream to future work (Tavangar et al. in prep.).
\figref{aau_on_sky}a shows the inferred stream and off-track density in stream-aligned sky position (longitude $\phi_1$ and latitude $\phi_2$).
The spur is the overdensity above the stream at $\phi_1 \simeq 6 \degree$.
It does not appear to connect to the main stream and instead ``floats'' above it, with an underdensity between the spur and the stream.
To verify that the underdensity is not caused by the location of our off-track nodes, we ran a version of the model with a tighter grid of nodes and recovered the same density gap.
We note that the spur is also recovered (at much lower significance) with simple proper-motion and color--magnitude cuts (\figref{simple_cut}).

We define the spur region as $4.5\degree < \phi_1 < 7\degree$ and $0.4\degree < \phi_2 - \phi_2^{\rm track} < 1.2\degree$, where $\phi_2^{\rm track}$ is the model's stream track, and the stream region as the same $\phi_1$ range with $\vert \phi_2 - \phi_2^{\rm track} \vert < 0.4\degree$.
We define high-probability members in either region to have $p_{\rm stream} + p_{\rm off} > 0.5$.
The spur also stands out when plotting these high-membership-probability stars (\figref{aau_on_sky}b).\footnote{The full sample, including membership probabilities, is accessible at \url{https://zenodo.org/records/25016601}}
The underdensity between the spur and the stream is again visible, but high-probability members extend more continuously from the spur toward the broadening.
It is unclear from these results whether the spur is connected to the broadening, but we discuss the implications of a link between the two in \secref{discussion}.
In the color--absolute magnitude diagram (\figref{aau_on_sky}c), the spur members lie on the stream's upper main sequence and turnoff, as expected if they are AAU stars.

We quantify the significance of this detection by comparing the number of high probability spur stars with \Gaia $G<20.5$ (where \Gaia is complete) to the expected number if the spur were not there (\ie stars drawn from just the background and stream components that the model would classify as high probability members).
We find 15 recovered members \vs 1.6 expected, or a significance of $6.2\sigma$.



\begin{figure}[t]
    \centering
    \includegraphics[width=\linewidth]{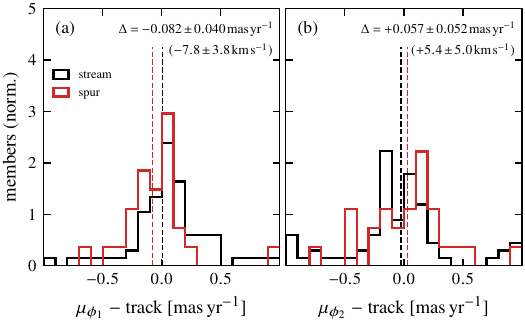}
    \caption{A histogram of the $\mu_{\phi_1}$ and $\mu_{\phi_2}$ values for high probability stream (black histogram) and spur (red histogram) members in $4.5\degree<\phi_1<7\degree$. The vertical dashed lines show the inverse variance weighted means of each distribution and the text in the upper right corner of the panels shows the difference between them in $\masyr$ and $\kms$.}
    \label{fig:vel_dist}
\end{figure}

In \figref{vel_dist}, we compare the proper motions of the spur and the stream at the same $\phi_1$ (no high probability spur members have \Gaia RVS or S$^5$ measurements so we do not consider radial velocities).
We find that the inverse-variance-weighted mean proper motions of the high-probability members differ by $\Delta(\mu_{\phi_1}, \mu_{\phi_2}) = (-0.082 \pm 0.040,\ 0.057 \pm 0.052)\masyr$.
We discuss what this offset implies for the spur's origin in \secref{formation}.

\section{Discussion} \label{sec:discussion}

\subsection{Comparison to the GD-1 spur} \label{sec:gd1_comp}

\begin{figure*}
    \centering
    \includegraphics[width=\textwidth]{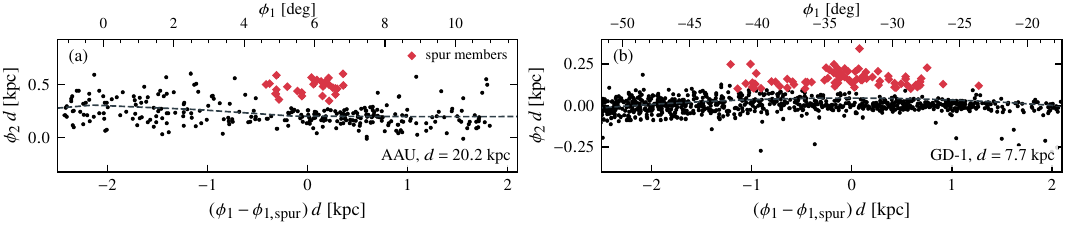}
    \caption{Two panels showing the AAU (top) and GD-1 (bottom) high probability members near each stream's spur.
    Both panels are plotted on the same physical scale, with the $\phi_1$ coordinate plotted as a second x-axis.
    The GD-1 high probability members are taken from the TPW25 catalog with $p_{\rm memb}>0.5$. We use $\phi_{1,{\rm spur}} = 5.8\degree$ as the center of the spur.}
    \label{fig:gd1_aau}
\end{figure*}

The GD-1 spur is the best-studied off-track feature among thin streams around the Milky Way, so it is therefore a natural point of comparison for the new feature in AAU.
\figref{gd1_aau} shows the high-probability members near each spur (top: AAU, bottom: GD-1) on the same physical scale, assuming distances of $20.2\kpc$ for the AAU spur \citep{Li:2021} and $7.7\kpc$ for the GD-1 spur \citep{Valluri:25}.
The two features have a few notable similarities.
Both spurs are located asymmetrically on one side of the main stream track, and neither shows a significant velocity offset from the stream (\secref{results} for AAU;
\citealt{Bonaca:20b} and Fig.~10 of TPW25 for GD-1).
Both spurs also lie near an under-density along the main stream, at $-1\degree < \phi_1 < 5\degree$ in AAU and $-45\degree < \phi_1 < -35\degree$ in GD-1
\citep{Price-Whelan_Bonaca:2018, Bonaca:2019}.
However, in GD-1's case, the spur appears to rise out of this under-density and is $\simeq 2 \kpc$ in length.
The AAU spur is shorter ($\simeq 1\kpc$) and appears to be separated from the stream by an under-density in $\phi_2$ (\secref{results}), though it is perhaps associated with lower-density debris toward $\phi_1\simeq 0\degree$ that may connect to the broadened section of the stream.
If so, the two spurs would be similar in both length and morphology, which could point to a similar formation mechanism.

This similarity is notable because the two streams otherwise have different properties.
AAU is about twice as long as GD-1 ($\simeq 20$ \vs $\simeq 10\kpc$ for GD-1; L21; \citealt{Bonaca:2019}) and is on a prograde rather than retrograde orbit.
The orbit of AAU is also more eccentric ($e = 0.51$ \vs $0.20$) and reaches a larger apocenter ($38.2$ \vs $20.8\kpc$) but with a similar pericenter ($12.1$ \vs $13.9\kpc$; \citealt{Malhan:2019b, Li:2022}).
The existence of spur-like features in streams with different orbits tentatively suggests that these may be common features among stellar streams in the Milky Way.

\subsection{Formation scenarios} \label{sec:formation}

A detailed exploration of the origin of the AAU spur is beyond the scope of this Letter, but we briefly discuss here a few possible formation mechanisms that have been suggested to explain the GD-1 spur.
The most explored scenario is a close flyby of a compact perturber, such as a dark matter subhalo, which perturbs a subset of stream stars onto slightly different orbits.
By tuning the properties of such an interaction (\eg perturber mass and compactness, time of perturbation, speed of perturbation, location and angle of impact), it is possible to create spur-like features in streams, especially when accompanied by a density gap (see grid of models in \citet{Bonaca:2019}).
Detailed models of the GD-1 spur generally favor a perturber that is more compact than expected for a CDM subhalo of similar mass, which has been interpreted as evidence for a core-collapsed SIDM subhalo (\citealt{Bonaca:2019, Zhang:2025, Nibauer:2026}; Abdelaziz et al., in prep.).
However, the origin of the GD-1 spur is still debated:
Other studies have proposed that GD-1's spur could have formed through perturbations from the Sagittarius dwarf galaxy \citep{Dillamore:2022} or from the stream's parent dwarf galaxy at the time of infall \citep{Segovia:2026}.

Because different perturbation scenarios can produce similar morphological features, the on-sky structure of a spur alone is unlikely to distinguish between these scenarios \citep{Bonaca:25}.
The kinematics of spur stars relative to the stream provides a more direct test, but is rarely predicted in detail by suggested models.
Assuming AAU's spur is at the same distance as the stream at its $\phi_1$ location ($20.2 \kpc$ from L21), the spur's tangential velocity differs from that of the stream by $7.8 \pm 3.8\kms$ along the stream and $5.4 \pm 5.0\kms$ across (\secref{results}).
While the measured velocity offset is only marginally inconsistent with zero, it is interesting to consider what the observed velocity and positional offset of the spur implies for its origin.

Taking the marginal velocity offset at face value, we can compare this to the spur's positional displacement from the stream, since the two give independent, order-of-magnitude estimates of the velocity kick that is required to have formed the spur.
A kick $\delta v$ changes a star's orbit by an angle of order $\delta v / v$, where $v \simeq 240\kms$ is the orbital speed of AAU near the spur, so a kick therefore displaces the star by up to $\sim r\,\delta v / v$ from the stream, where $r \simeq 21\kpc$ is the Galactocentric radius of the spur.
The observed displacement of $\simeq 0.3\kpc$ ($\simeq 0.8\degree$) therefore implies $\delta v \sim 3\kms$, which is plausible given the large uncertainties on the measured velocity offset.
In the impulse approximation, a perturber with a mass $M$ and scale radius $r_s$ that passes the stream at relative speed $w$ and impact parameter $b$ imparts a kick $\delta v \lesssim G \, M / (w \, \sqrt{b^2 + r_s^2})$ \citep[\eg][]{Erkal:2016}, so a kick implies a perturber mass of
\begin{equation}
    M \approx 1.4 \times 10^7\Msun \,
    \left(\frac{\delta v}{3\kms}\right) \,
    \left(\frac{\sqrt{b^2 + r_s^2}}{100\pc}\right)\,
    \left(\frac{w}{200\kms}\right)
    \quad .
\end{equation}
CDM subhalos are extended and have a mass--size relation $r_s \simeq 1.05\kpc\,(M / 10^8\Msun)^{1/2}$ \citep{Erkal:2016}, so a CDM subhalo would need $M \sim 10^8$--$10^9\Msun$ to produce such kicks.
A less massive perturber would need to be more compact, as for the GD-1 spur \citep{Bonaca:2019}.
However, these are only order-of-magnitude estimates, because the perturber's mass, size, impact parameter, relative speed, and time of encounter are all correlated.
Also, the present-day velocity offset can significantly differ from the original kick offset depending on the orbital phase of the stream.
None of the spur members currently have spectroscopic radial velocities, so combining the new \Gaia proper motions with targeted follow-up spectroscopy will measure the full three-dimensional velocity offset of the spur, which, together with detailed models of the encounter, will help break these degeneracies and provide a cleaner test of these formation scenarios.



\subsection{Comparison to \Gaia DR3} \label{sec:dr3_comp}

\begin{figure*}
    \centering
    \includegraphics[width=\linewidth]{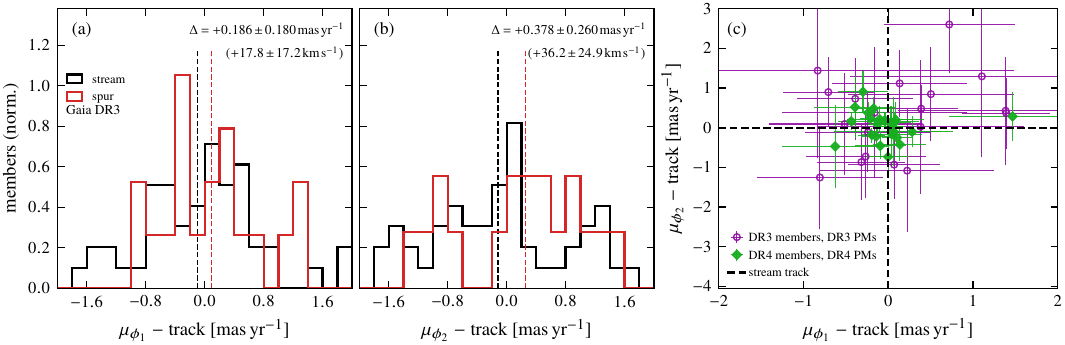}
    \caption{Panels (a) and (b): The same as \figref{vel_dist} but for the model run using \Gaia DR3 data.
    Panel (c): The proper motions of the high probability spur stars in the \Gaia DR3 (purple open circles) and DR4 (green diamonds) model runs, relative to the recovered stream $\mu_{\phi_1}$ and $\mu_{\phi_2}$ tracks.
    }
    \label{fig:dr3_pms}
\end{figure*}

We test the necessity of the \Gaia DR4 astrometric precision to recover the spur feature by running exactly the same pipeline on the \Gaia DR3 dataset.
We are able to recover the spur feature but it is a less significant ($3.8\sigma$) detection and is not robust to different model choices.
For instance, if instead of choosing the best CMD training flow from our 12 choices we choose the worst one (note that this flow was still fit to the background subsample) the spur disappears as an off-track feature.
The same happens if we choose a narrower prior on the off-track distributions (proper motions within ${\rm min}(3\sigma,0.15 \masyr)$ and radial velocities within ${\rm min}(3\sigma,6 \kms)$ of the stream's kinematics at the same $\phi_1$ location).

In \figref{dr3_pms}, we show the proper motion distribution of high probability spur and stream members from the DR3 run.
Comparing to \figref{vel_dist}, which shows the same thing for the DR4 run, we observe that the DR3 version enables far looser constraints on the proper motion offset between the spur and the stream.
\figref{dr3_pms}c demonstrates why the constraint is looser by showing the measured proper motions and errors of spur members recovered in the DR3 and DR4 runs; the errors shrink significantly in DR4 and the spur proper motion distribution tightens.


\section{Summary and Conclusion} \label{sec:summary}


In this Letter, we use astrometry from \Gaia DR4 and photometry from DES to model the AAU stream with \texttt{thalweg}, a flexible framework that enables modeling complex stream morphologies in a rigorous statistical framework.
This analysis yields three main results.
First, we report the discovery of a new off-track spur in AAU at $\phi_1 \simeq 6\degree$, which is separated from the nearby part of the stream on the sky by an under-density.
Second, using the precise proper motions from \Gaia DR4, we find that the spur is broadly comoving with the stream, but with a velocity offset of $7.8 \pm 3.8\kms$ along the stream (in the $\phi_1$ direction).
Third, we recover the same spur when we apply \texttt{thalweg} to \Gaia DR3 data, but the DR3 proper motions are not precise enough to measure the spur's kinematics or to detect any velocity offset from the stream.
Features like this can therefore be found even in existing data with models that account for off-track structure, whereas models with a single stream track absorb such stars into the stream width or the background component.

With the kink, the broadening, and now the spur, AAU may have experienced several separate perturbations along its orbit and clearly displays a complex morphology.
Together with the GD-1 spur, this suggests that off-track features may be common among thin stellar streams in the Milky Way.
Applying \texttt{thalweg} to the many streams with \Gaia DR4 astrometry and deep photometry should therefore yield a census of such features across streams on different orbits, and hence across different regions of the Galaxy.
Because the populations of dark matter subhalos and of baryonic perturbers are both expected to vary systematically across the Galaxy, such a census, combined with the kinematics of each feature from \Gaia DR4 and targeted spectroscopy, offers a promising way to separate their effects and to constrain the nature of dark matter.

\section*{Acknowledgments}
KT's and KVJ's contributions were funded by Simons Foundation grant 1018465.
Support for this work was provided by NASA through the NASA Hubble Fellowship grant HST-HF2-51600.001-A awarded by the Space Telescope Science Institute, which is operated by the Association of Universities for Research in Astronomy, Incorporated, under NASA contract NAS5-26555.
This work was supported by The Brinson Foundation through a Brinson Prize Fellowship awarded to Nathaniel Starkman.  Support for JN was provided by Harvard University through the Institute for Theory and Computation Fellowship and by the National Science Foundation under Cooperative Agreement PHY-2525568 (The NSF AI Institute for Artificial Intelligence and Fundamental Interactions).

This project was developed in part at the 2026 Gaia Relay in New York City, hosted by the Center for Computational Astrophysics of the Flatiron Institute.

This work used computing resources and data services provided by the Flatiron Institute, including the Gaia DR4 mirror and computing infrastructure supported by the Scientific Computing Core at the Flatiron Institute, a division of the Simons Foundation.

This work has made use of data from the European Space Agency (ESA) mission
{\it Gaia} (\url{https://www.cosmos.esa.int/gaia}), processed by the {\it Gaia}
Data Processing and Analysis Consortium (DPAC,
\url{https://www.cosmos.esa.int/web/gaia/dpac/consortium}). Funding for the DPAC
has been provided by national institutions, in particular the institutions
participating in the {\it Gaia} Multilateral Agreement.

This project used public archival data from the Dark Energy Survey (DES). Funding for the DES Projects has been provided by the DOE and NSF (USA), MISE (Spain), STFC (UK), HEFCE (UK), NCSA (UIUC), KICP (U. Chicago), CCAPP (Ohio State), MIFPA (Texas A\&M), CNPQ, FAPERJ, FINEP (Brazil), MINECO (Spain), DFG (Germany) and the collaborating institutions in the Dark Energy Survey, which are Argonne Lab, UC Santa Cruz, University of Cambridge, CIEMAT-Madrid, University of Chicago, University College London, DES-Brazil Consortium, University of Edinburgh, ETH Z{\"u}rich, Fermilab, University of Illinois, ICE (IEEC-CSIC), IFAE Barcelona, Lawrence Berkeley Lab, LMU M{\"u}nchen and the associated Excellence Cluster Universe, University of Michigan, NOAO, University of Nottingham, Ohio State University, OzDES Membership Consortium, University of Pennsylvania, University of Portsmouth, SLAC National Lab, Stanford University, University of Sussex, and Texas A\&M University.

Based in part on observations at Cerro Tololo Inter-American Observatory, National Optical Astronomy Observatory, which is operated by the Association of Universities for Research in Astronomy (AURA) under a cooperative agreement with the National Science Foundation.

Database access and other data services are provided by the Astro Data Lab.

\software{\texttt{numpy} \citep{numpy:20}, \texttt{Astropy} \citep{Astropy:13, Astropy:18, Astropy:22}, \texttt{jax} \citep{jax:18}, \texttt{numpyro} \citep{Bingham:19, Phan:19}}, \texttt{thalweg} \citep{thalweg_zenodo}



\bibliography{main}{}
\bibliographystyle{aasjournal}

\appendix
\begin{figure}
    \centering
    \includegraphics[width=\linewidth]{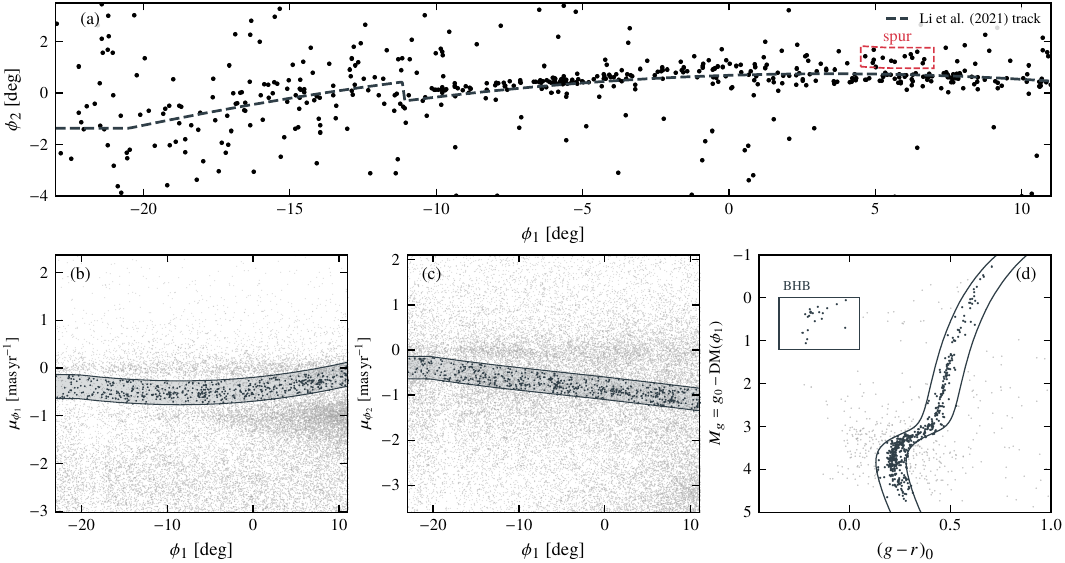}
    \caption{Panel (a): All stars in \Gaia DR4 that pass the proper motion and photometric cuts shown in panels (b)--(d).
    Panel (b): The cut made in $\mu_{\phi_1}$, which selects all stars within $0.25 \masyr$ of $\mu_{\phi_1}^{\rm L21}$.
    Panel (c): The cut made in $\mu_{\phi_2}$, which selects all stars within $0.25 \masyr$ of $\mu_{\phi_2}^{\rm L21}$.
    Panel (d): The cut made in photometric space, described in \secref{data}.
    Stars passing all three of the cuts in panels (b)--(d) are highlighted in black.
    The gray stars in panels (b) and (c) are those that pass the photometric cut only, while the gray stars in panel (d) are those that pass the two proper motion cuts.}
    \label{fig:simple_cut}
\end{figure}

We show in panel (a) of \figref{simple_cut} that the spur is still recovered, albeit at lower significance, if we use simple proper motion and color magnitude cuts rather than our more sophisticated modeling framework.
Stars are plotted if they lie within $0.25 \masyr$ of the L21 proper motion tracks (\figref{simple_cut}b and \ref{fig:simple_cut}c) and pass the photometric cut described in \secref{data} (\figref{simple_cut}d).
This yields 491 stars overall of which 13 are in the spur region.

\end{document}